\documentclass[%
 reprint,
superscriptaddress,
amsmath,amssymb,
aps,
prapplied,
]{revtex4-2}

\usepackage[colorlinks,linkcolor=blue,anchorcolor=blue,citecolor=blue]{hyperref}

\usepackage{float}
\usepackage{graphicx}
\usepackage{dcolumn}
\usepackage{bm}

\usepackage{braket}

\begin{document}

\preprint{APS/123-QED}

\title{Tighter phase-error bound from joint finite statistics in decoy-state BB84}

\author{Xiang Wang}
\email{These authors contributed equally to this work.}
\author{Jia-Xuan Li}
\email{These authors contributed equally to this work.}

\author{Feng-Yu Lu}
\affiliation{Laboratory of Quantum Information, University of Science and Technology of China, Hefei 230026, China}
\affiliation{Anhui Province Key Laboratory of Quantum Network, University of Science and Technology of China, Hefei 230026, China}
\affiliation{CAS Center for Excellence in Quantum Information and Quantum Physics, University of Science and Technology of China, Hefei 230026, China}

\author{Zhen-Qiang Yin}
\email{yinzq@ustc.edu.cn}
\author{Shuang~Wang}
\email{wshuang@ustc.edu.cn}

\author{Wei Chen}
\author{De-Yong He}
\author{Guang-Can Guo}
\author{Zheng-Fu Han}

\affiliation{Laboratory of Quantum Information, University of Science and Technology of China, Hefei 230026, China}
\affiliation{Anhui Province Key Laboratory of Quantum Network, University of Science and Technology of China, Hefei 230026, China}
\affiliation{CAS Center for Excellence in Quantum Information and Quantum Physics, University of Science and Technology of China, Hefei 230026, China}
\affiliation{Hefei National Laboratory, University of Science and Technology of China, Hefei 230088, China}

\date{\today}

\begin{abstract}
Finite statistical fluctuations limit the performance of quantum key distribution, particularly in free-space and mobile links where channel loss and short communication windows restrict data collection. In conventional phase-error estimation for decoy-state BB84, combining separate worst-case estimates of single-photon detection and error counts can introduce additional conservatism. Here, we develop a joint finite-statistics approach that obtains a tighter phase-error bound by consistently accounting for these counts within the constraints imposed by decoy-state estimation. We prove that the method preserves the original parameter-estimation failure budget and composable-security guarantee, without modifying the underlying quantum communication protocol. Simulations using both analytical and numerical statistical tools show higher secret-key rates and reduced sifted-data requirements for positive key generation in the investigated finite-block regime, with the largest relative gains near the positive-key threshold. By reducing finite-data requirements, this approach may facilitate secure key generation during short communication windows in satellite-to-ground and mobile-platform links, supporting the development of more flexible quantum networks.

\end{abstract}

\maketitle

\section{\label{sec:introduction}Introduction}

Quantum key distribution (QKD) \cite{bennett2014quantum,ekert1991quantum} allows two distant users to establish secret keys whose security is based on quantum physics rather than computational assumptions \cite{shor2000simple,renner2008security,portmann2022security}. The security of a practical QKD implementation \cite{scarani2009security,lo2014secure,xu2020secure}, however, has to be established from a finite amount of experimental data \cite{scarani2008quantum,tomamichel2012tight,lim2014concise,curty2014finite,curras2021tight,zapatero2024finite}. 
This requirement can be particularly demanding for free-space QKD, especially over satellite and other mobile links \cite{schmitt2007experimental,nauerth2013air,wang2013direct,vallone2015experimental,liao2017satellite,pugh2017airborne,bedington2017progress,yin2020entanglement,tian2024experimental,li2025microsatellite}. Their high and time-dependent loss, limited contact time, and restricted opportunities for data acquisition can make it difficult to accumulate the block size required for a positive secret key \cite{sidhu2022finite,roger2023real}.  Consequently, even a moderate reduction of the finite-data requirement can translate into a substantial saving of communication time and experimental resources \cite{lim2021small,islam2024finite}.

Reducing this data requirement calls for tighter parameter estimation in the finite-key security analysis. In practical BB84 implementations using phase-randomized weak coherent pulses, the decoy-state method \cite{hwang2003quantum,lo2005decoy,wang2005beating} estimates the single-photon contribution from observations obtained with different source intensities \cite{ma2005practical,lucamarini2013efficient,rusca2018finite}. In the finite-key regime, this estimation relies on statistical confidence bounds to constrain the single-photon detection and error counts \cite{lim2014concise}. The estimated single-photon bit-error contribution in the test basis is then used, through random sampling without replacement, to bound the unobserved phase-error rate of the single-photon key bits \cite{tomamichel2012tight,tomamichel2017largely}. Since this bound determines the privacy-amplification cost \cite{tomamichel2011uncertainty}, its tightness directly affects the extractable secret-key length. Considerable effort has therefore been devoted to improving finite-key performance through refined statistical estimation and numerical security analysis \cite{yu2015statistical, zhang2017improved,yin2020tight,bunandar2020numerical}. More recently, sharper confidence bounds for Bernoulli statistics and tighter random-sampling bounds have been derived, further reducing the data requirements for secure key generation~\cite{mannalath2025sharp}.

Despite these advances, further improvement is possible by preserving the physical consistency of the single-photon statistics entering phase-error estimation. The test and key events form complementary subsets of the same single-photon population, and the single-photon test errors belong to the test subset. Their counts therefore describe one physical realization of the protocol and must be used consistently when inferring the phase errors of the key bits. In the conventional treatment considered here, separately selected worst-case estimates need not correspond to such a realization \cite{mannalath2025sharp}. This can introduce additional conservatism into the phase-error bound and increase the privacy-amplification cost, even when the underlying statistical tools are already tight.

In this work, we develop a joint finite-statistics approach that retains this physical consistency throughout phase-error estimation. By combining the decoy-state confidence bounds with the constraints shared by the single-photon detection and error counts, we obtain a tighter phase-error estimate that consistently accounts for the complementary test and key samples. The improvement comes from making fuller use of the available count information, avoiding additional conservatism introduced by separately selected worst-case estimates. We prove that the construction preserves the original parameter-estimation failure budget and composable-security guarantee, and that the analytical joint bound is no larger than the conventional estimate for identical statistical inputs. The method uses the same experimental data and requires no modification of the quantum communication protocol. We also establish an efficient evaluation method for the analytical bound without introducing further relaxation.

We assess the resulting finite-key performance for three-intensity decoy-state BB84 using both analytical and numerical statistical tools. Comparisons within each statistical configuration show that the joint treatment increases the achievable secret-key rate, with the strongest relative benefit near the positive-key threshold. At a total system loss of 30 dB, the analytical implementation reduces the first positive-key block size on the sampled grid by approximately 40\%. The improvement also persists when numerical statistical tools are used, demonstrating the importance of consistently combining the estimated single-photon counts alongside tightening the individual statistical bounds. These results indicate that the approach can improve the use of limited experimental data and may facilitate secure key generation in free-space and mobile links with restricted acquisition windows.

The rest of this paper is organized as follows.  In Sec. \ref{sec:protocol}, we describe the decoy-state BB84 protocol and the finite-key quantities used in the analysis.  In Sec. \ref{sec:phase}, we present the tighter phase-error bound, its physical interpretation, and the complete security proof.  Section \ref{sec:simulation} gives the numerical results.  The paper is concluded in Sec. \ref{sec:conclusion}.

\section{\label{sec:protocol}Protocol}

\subsection{Protocol description and observed data}

We consider the three-intensity decoy-state BB84 protocol with finite data. We adopt a fixed-length implementation, with the acceptance thresholds and output key length specified below fixed before each protocol run. In each of the $T$ transmission rounds, Alice chooses a bit $y_i\in\{0,1\}$ uniformly at random, a basis $a_i\in\{Z,X\}$ with probability $q_{a_i}$, and an intensity $k_i\in\mathcal K=\{\mu,\nu,\omega\}$ with probability $p_{k_i}$. We assume

\begin{equation}
 \mu>\nu>\omega\geq 0,
 \qquad \sum_{k\in\mathcal K}p_k=1,
 \qquad q_Z+q_X=1 .
 \label{eq:source_parameters}
\end{equation}

Alice prepares a phase-randomized weak coherent pulse in the selected BB84 state and sends it to Bob.  Bob independently chooses a basis $b_i\in\{Z,X\}$ with probability $q_{b_i}$ and records either a binary outcome or a no-click event.  
Then, Alice and Bob announce their basis and intensity choices.  They randomly select $N_Z$ detected, basis-matched $Z$ rounds as the sifted key block and $N_X$ detected, basis-matched $X$ rounds as the test block.  For $b\in\{Z,X\}$ and $k\in\mathcal K$, let $n_{b,k}$ denote the number of selected detections associated with intensity $k$.  Thus,

\begin{equation}
 \sum_{k\in\mathcal K}n_{b,k}=N_b .
 \label{eq:observed_detection_partition}
\end{equation}

Alice and Bob reveal and compare their bit values in the $X$ block.  For each intensity $k$, let $m_{X,k}$ denote the number of mismatches. The total $X$-basis error count is

\begin{equation}
 M_X=\sum_{k\in\mathcal K}m_{X,k}.
 \label{eq:observed_error_partition}
\end{equation}
Together, the detection and error counts $\{n_{Z,k},n_{X,k},m_{X,k}:k\in\mathcal K\}$ constitute the observed data used for parameter estimation.  Alice and Bob use these data to construct the finite-data decoy-state bounds summarized in Appendix~\ref{app:decoy}. If the estimates satisfy the preset acceptance conditions specified below, they proceed with error correction and error verification, followed, upon successful verification, by privacy amplification to the predetermined key length; otherwise, they abort.


\subsection{Single-photon quantities and secret-key length}

The security analysis isolates the single-photon contributions to the sifted key and test data.  Let $n_{1,Z}$ and $n_{1,X}$ denote the numbers of single-photon detection events in the key and test blocks, respectively, and let $m_{1,X}$ denote the number of bit errors among the $n_{1,X}$ test events.  The quantity relevant to privacy amplification is the phase-error rate of the single-photon key block.  Denoting its unobserved phase-error count by $m_{1,Z}^{\rm ph}$, we define

\begin{equation}
 \phi_{1,Z}=\frac{m_{1,Z}^{\rm ph}}{n_{1,Z}} .
 \label{eq:phase_error_definition}
\end{equation}

The single-photon quantities $n_{1,Z}$, $n_{1,X}$, and $m_{1,X}$ are not directly observed. Instead, finite-data decoy-state estimation provides a separate confidence interval for each quantity

\begin{equation}
 \begin{split}
  n_{1,Z}^{L}\leq n_{1,Z}\leq n_{1,Z}^{U},\qquad
  n_{1,X}^{L}\leq n_{1,X}\leq n_{1,X}^{U},\\
  m_{1,X}^{L}\leq m_{1,X}\leq m_{1,X}^{U}.
 \end{split}
 \label{eq:marginal_decoy_bounds}
\end{equation}
The explicit bounds and their failure-probability allocation are given in Appendix~\ref{app:decoy}.

For the fixed-length implementation, Alice and Bob set a positive single-photon count threshold $n_{1,Z}^{\rm th}$ and a phase-error threshold $0\leq\phi_{1,Z}^{\rm th}<1/2$ before the protocol run. The parameter-estimation test accepts if $n_{1,Z}^{L}\geq n_{1,Z}^{\rm th}$ and $\phi_{1,Z}^{U}\leq\phi_{1,Z}^{\rm th}$. The probability that this test accepts while either $n_{1,Z}<n_{1,Z}^{\rm th}$ or $\phi_{1,Z}>\phi_{1,Z}^{\rm th}$ is required to be at most $\epsilon_{\rm PE}$, as established below.

With error-verification failure probability $\epsilon_{\rm cor}$, privacy-amplification error $\epsilon_{\rm PA}$, and slack parameter $\delta>0$, an achievable fixed secret-key length is \cite{mannalath2025sharp}
\begin{equation}
 \ell=\left\lfloor
 n_{1,Z}^{\rm th}
 \bigl[1-h_2(\phi_{1,Z}^{\rm th})\bigr]
 -\lambda_{\rm EC}
 -\log_2\!\frac{1}
 {2\epsilon_{\rm cor}\epsilon_{\rm PA}^{2}\delta}
 \right\rfloor ,
 \label{eq:secret_key_length}
\end{equation}
where $h_2(x)=-x\log_2x-(1-x)\log_2(1-x)$ and $\lambda_{\rm EC}$ is a preset upper bound on the information revealed during error correction. The protocol aborts if this leakage budget is exceeded, and a nonpositive key length corresponds to zero key output. The verification cost is included in the logarithmic finite-size term. The resulting key is $\epsilon_{\rm cor}$-correct and $\epsilon_{\rm sec}$-secret with
\begin{equation}
 \epsilon_{\rm sec}
 =2\bigl(\sqrt{\epsilon_{\rm PE}}+\delta\bigr)
 +\epsilon_{\rm PA}.
 \label{eq:secrecy_parameter}
\end{equation}

\section{\label{sec:phase}Tighter phase-error bound}

\subsection{Conventional phase-error estimate}

For compactness, define

\begin{equation}
 z=n_{1,Z},\qquad s=n_{1,X},\qquad m=m_{1,X}.
 \label{eq:short_notation}
\end{equation}

Here, the $X$-basis block provides a random test sample of size $s$ with observed error rate $m/s$, while the $z$ single-photon events in the $Z$-basis block form the complementary key sample.  The sharp random-sampling relation of Ref.~\cite{mannalath2025sharp}, reviewed in Appendix~\ref{app:statistics}, gives the phase-error threshold

\begin{equation}
 q_{\epsilon}(z,s,m)
 =\frac{(z+s)\Gamma^{+}_{s,\epsilon}(m/s)-m}{z}.
 \label{eq:sharp_sampling_threshold}
\end{equation}
When evaluated at the actual single-photon statistics, this threshold
satisfies

\begin{equation}
 \Pr\!\left[
 \phi_{1,Z}>
 q_{\epsilon}(n_{1,Z},n_{1,X},m_{1,X})
 \right]\leq\epsilon.
 \label{eq:sharp_sampling_statement}
\end{equation}
In decoy-state BB84, however, the three single-photon quantities are not directly observed; only the separate confidence intervals in Eq.~\eqref{eq:marginal_decoy_bounds} are available.  The conventional construction in Ref.~\cite{mannalath2025sharp} obtains a closed-form upper envelope by bounding the different occurrences of these quantities separately:

\begin{equation}
 \phi_{\rm conv}
 =\min\!\left\{1,
 \frac{(z_U+s_U)
 \Gamma^{+}_{s_L,\epsilon}(m_U/s_L)-m_L}{z_L}
 \right\},
 \label{eq:conventional_marginal_bound}
\end{equation}
where $(z_L,z_U,s_L,s_U,m_L,m_U)$ denote the corresponding endpoints in Eq.~\eqref{eq:marginal_decoy_bounds}. We assume $z_L>0$ and $s_L>0$, and restrict all count and rate arguments to their physical ranges.

On the event that all individual confidence intervals hold simultaneously, Eq.~\eqref{eq:conventional_marginal_bound} upper-bounds the sampling threshold evaluated at the actual single-photon statistics and therefore provides a valid phase-error estimate. Its looseness arises from treating different occurrences of the same quantities independently: it uses $z_U+s_U$ for the total count but $z_L$ for the key-block denominator, and it combines $m_U/s_L$ inside the confidence function with the subtracted value $m_L$. Although each replacement is individually conservative, the resulting endpoints need not be simultaneously attainable by any single triple $(z,s,m)$.  Consequently, $\phi_{\rm conv}$ can exceed the largest phase-error threshold that is actually compatible with the observed decoy-state data.

\subsection{Joint finite-statistics estimate}

Although decoy-state estimation provides separate confidence intervals, the corresponding single-photon counts describe one realization of the protocol. In that realization, $z$ and $s$ are the integer numbers of single-photon detections in the key and test blocks, respectively, while $m$ is the number of bit errors among the $s$ test events.  These quantities must therefore be used consistently wherever they enter the random-sampling relation.
For a given realization, the phase-error threshold takes the form

\begin{equation}
 \begin{split}
 q_{\epsilon}(z,s,m)
 ={}&\frac{m}{s}
 +\left(1+\frac{s}{z}\right)
 \left[
 \Gamma^{+}_{s,\epsilon}\!\left(\frac{m}{s}\right)
 -\frac{m}{s}
 \right].
 \end{split}
 \label{eq:decomposed_threshold}
\end{equation}
The first term is the observed error rate in the test block, whereas the second term accounts for the finite-sampling uncertainty in transferring this information to the key block.  Importantly, the same values of $s$ and $m$ determine both contributions, and the factor $1+s/z$ couples the sampling penalty to the sizes of the two blocks.  This dependence is relaxed when different occurrences of these quantities are bounded by separately selected endpoints.

The decoy-state confidence intervals do not determine a unique realization, but restrict the possible single-photon detection and error counts.  We collect all count configurations consistent with these intervals and with the physical requirement that the number of test errors cannot exceed the number of test detections:

\begin{equation}
 \mathcal F=
 \left\{
 (z,s,m)\in\mathbb Z^3\ \middle|\
 \begin{array}{l}
  \underline z\leq z\leq\overline z,\\
  \underline s\leq s\leq\overline s,\\
  \underline m\leq m\leq\overline m,\\
  0\leq m\leq s
 \end{array}
 \right\}.
 \label{eq:joint_feasible_set}
\end{equation}
For $x\in\{z,s\}$, the integer limits are $\underline x=\max\{1,\lceil x_L\rceil\}$ and $\overline x=\lfloor x_U\rfloor$, while $\underline m=\max\{0,\lceil m_L\rceil\}$ and $\overline m=\lfloor m_U\rfloor$.  These limits retain every integer count compatible with the corresponding confidence intervals.  Any further exact relations supplied by the decoy-state estimator can be incorporated into $\mathcal F$ in the same way.

Because parameter estimation leaves several possible single-photon configurations, the phase-error bound must remain valid for the configuration that is least favorable to key generation.  We therefore evaluate the random-sampling threshold for every configuration in $\mathcal F$ and take the largest value:

\begin{equation}
 \phi_{\rm joint}
 =\min\left\{1,
 \max_{(z,s,m)\in\mathcal F}q_{\epsilon}(z,s,m)
 \right\}.
 \label{eq:joint_phase_bound}
\end{equation}
Each candidate in this maximization represents a complete count configuration: the values of $z$, $s$, and $m$ are kept together throughout the phase-error calculation.  Since the actual single-photon counts belong to $\mathcal F$ whenever the decoy-state confidence intervals hold, Eq.~\eqref{eq:joint_phase_bound} covers every realization compatible with the observed data. 
 
When the joint and conventional estimates use the same decoy-state confidence intervals, random-sampling function, and failure-probability allocation, the conventional endpoint-wise expression upper-bounds $q_{\epsilon}(z,s,m)$ for every configuration in $\mathcal F$.  Consequently,

\begin{equation}
 \phi_{\rm joint}\leq\phi_{\rm conv}.
 \label{eq:joint_no_worse}
\end{equation}
The joint estimate is therefore never less favorable than the conventional one and can be strictly tighter when the separately selected worst-case endpoints cannot occur in the same count configuration.

\subsection{Security of the improved bound}

The joint estimate uses the same decoy-state observations and sharp random-sampling relation as the conventional analysis.  Its security can therefore be understood by tracking the two statistical failures that could invalidate the phase-error estimate.

First, the decoy-state confidence intervals may fail to contain the actual single-photon detection and error counts. Let $\Lambda$ denote the event that all lower and upper bounds in Eq.~\eqref{eq:marginal_decoy_bounds} hold simultaneously.  The failure-probability allocation derived in Appendix~\ref{app:decoy} gives

\begin{equation}
 \Pr(\bar{\Lambda})\leq 15\epsilon.
 \label{eq:decoy_failure_main}
\end{equation}

Second, even for the actual single-photon counts, the random-sampling threshold may underestimate the phase-error rate.  Define the sampling success event
 
\begin{equation}
 \mathcal S=
 \left\{
 \phi_{1,Z}\leq
 q_{\epsilon}(n_{1,Z},n_{1,X},m_{1,X})
 \right\}.
 \label{eq:sampling_success_event}
\end{equation}
The sharp random-sampling relation ensures that

\begin{equation}
 \Pr(\bar{\mathcal S})\leq\epsilon.
 \label{eq:sampling_failure_actual}
\end{equation}
This guarantee holds for every fixed single-photon block size and underlying error configuration, and therefore also after averaging over the values arising in the protocol.

When $\Lambda$ occurs, the actual key-block count, test-block count, and test error count satisfy all the constraints used to construct $\mathcal F$. Consequently,

\begin{equation}
 (n_{1,Z},n_{1,X},m_{1,X})\in\mathcal F.
 \label{eq:true_counts_in_feasible_set}
\end{equation}

When $\mathcal S$ also occurs, the phase-error rate is bounded by the random-sampling threshold evaluated at these actual counts.  Because this count configuration is included in the maximization defining $\phi_{\rm joint}$, the joint estimate necessarily covers its threshold.  If the untruncated maximum is greater than one, $\phi_{\rm joint}=1$ and the phase-error bound is automatically valid. Otherwise,

\begin{equation}
 \phi_{1,Z}
 \leq q_{\epsilon}(n_{1,Z},n_{1,X},m_{1,X})
 \leq \phi_{\rm joint}.
 \label{eq:joint_coverage_on_success}
\end{equation}

A failure of the joint phase-error bound can therefore occur only if either the decoy-state confidence intervals fail or the random-sampling statement fails:

\begin{equation}
 \{\phi_{1,Z}>\phi_{\rm joint}\}
 \subseteq
 \bar{\Lambda}\cup\bar{\mathcal S}.
 \label{eq:joint_failure_inclusion}
\end{equation}

No independence assumption between the two failure events is required. Applying the union bound gives

\begin{equation}
 \Pr[\phi_{1,Z}>\phi_{\rm joint}]
 \leq \Pr(\bar{\Lambda})+\Pr(\bar{\mathcal S})
 \leq16\epsilon.
 \label{eq:joint_failure_probability}
\end{equation}

Assigning the common failure probability $\epsilon=\epsilon_{\rm PE}/16$ to the constituent statistical statements therefore yields
\begin{equation}
 \Pr[\phi_{1,Z}>\phi_{\rm joint}]
 \leq\epsilon_{\rm PE}.
 \label{eq:joint_parameter_estimation_security}
\end{equation}
The feasible-set maximization requires no additional failure-probability allocation, since the actual count configuration is included whenever $\Lambda$ occurs. Taking $\phi_{1,Z}^{U}=\phi_{\rm joint}$ in the acceptance test of Sec.~II~B, acceptance together with $\Lambda\cap\mathcal S$ guarantees $n_{1,Z}\geq n_{1,Z}^{\rm th}$ and $\phi_{1,Z}\leq\phi_{1,Z}^{\rm th}$. Hence, acceptance with a violation of either threshold has probability at most $16\epsilon=\epsilon_{\rm PE}$, which establishes the parameter-estimation requirement for the fixed key length in Eq.~\eqref{eq:secret_key_length}.

\section{\label{sec:simulation}Numerical simulation}

\subsection{ Simulation settings}

We evaluate the finite-key performance of joint phase-error estimation for three-intensity decoy-state BB84 using both the analytical and numerical statistical tools of Ref.~\cite{mannalath2025sharp}. For each statistical configuration, the conventional and joint estimates use the same decoy-state confidence bounds, random-sampling tool, and security-parameter allocation. The analytical configuration uses the closed-form confidence bounds and sampling threshold reviewed in Appendix~\ref{app:statistics}. The numerical configuration uses the numerical confidence bounds for Bernoulli statistics and the exact hypergeometric confidence limits of ~\cite{mannalath2025sharp}. 

The detection and error counts used in the simulations are obtained from the mean behavior of the fixed-loss channel model described in Appendix~\ref{app:channel}. We assume a total system loss of $\lambda=30~\mathrm{dB}$, including channel attenuation and detector inefficiency, a dark-count rate of $p_d=6\times10^{-7}$, and an optical misalignment error of $e_{\mathrm{mis}}=5\times10^{-3}$. The vacuum intensity is fixed at $\omega=10^{-4}$. We set the error-correction efficiency to $f_{\mathrm{EC}}=1.19$, with leakage $\lambda_{\mathrm{EC}}=f_{\mathrm{EC}}N_Zh_2(\theta)$, where $\theta$ is the overall QBER predicted by the channel model. The fixed simulation parameters are summarized in Table~\ref{tab:simulation_parameters}.

\begin{table}[t]
 \caption{Parameters used in the numerical simulations.  The signal and decoy intensities $\mu$ and $\nu$, their
 selection probabilities, and the test-basis probability are optimized.}
 \label{tab:simulation_parameters}
 \begin{ruledtabular}
 \begin{tabular}{lcc}
 Total loss & $\lambda$ & $30~\mathrm{dB}$ \\
 Dark-count rate & $p_d$ & $6\times10^{-7}$ \\
 Misalignment error & $e_{\rm mis}$ & $5\times10^{-3}$ \\
 Vacuum intensity & $\omega$ & $10^{-4}$ \\
 Error-correction efficiency & $f_{\rm EC}$ & $1.19$ \\
 Parameter-estimation failure & $\epsilon_{\rm PE}$ & $4\times10^{-16}$ \\
 Correctness failure & $\epsilon_{\rm cor}$ & $10^{-8}$ \\
 Privacy-amplification error & $\epsilon_{\rm PA}$ & $10^{-8}$ \\
 Slack parameter & $\delta$ & $10^{-8}$ \\
 \end{tabular}
 \end{ruledtabular}
\end{table}

We consider a sifted block containing $N_Z$ detections in the key basis and $N_X$ detections in the test basis, with $N=N_Z+N_X$. Since Alice and Bob independently choose their bases with the same probabilities, the simulated block sizes are assigned as $N_b=Nq_b^2/(q_Z^2+q_X^2)$ for $b\in \{Z,X\}$. The intensity-resolved detection and test-error counts are calculated according to Appendix~\ref{app:channel} and used to obtain the single-photon confidence bounds in Appendix~\ref{app:decoy}. We characterize the performance by the secret-key rate

\begin{equation}
 R=\frac{\ell}{N},
 \label{eq:simulation_key_fraction}
\end{equation}
which is normalized to the total number of sifted detections, including those used for parameter estimation.
The security parameters are chosen as
\begin{equation}
 \epsilon_{\rm PE}=4\times10^{-16},\qquad
 \epsilon_{\rm cor}=\epsilon_{\rm PA}=\delta=10^{-8}.
 \label{eq:simulation_security_parameters}
\end{equation}

Following the allocation in Sec.~\ref{sec:phase}, each one-sided decoy-state confidence statement and the random-sampling bound use $\epsilon=\epsilon_{\mathrm{PE}}/16=2.5\times10^{-17}$. These settings give $\epsilon_{\mathrm{sec}}=7\times10^{-8}$ through Eq.~\eqref{eq:secrecy_parameter}. For each block size $N$, we optimize $\mu$, $\nu$, $p_\mu$, $p_\nu$, and $q_X$ independently for the two methods, with $p_\omega=1-p_\mu-p_\nu$ and $q_Z=1-q_X$. Thus, both methods are compared after optimizing their source and basis-selection parameters under the same channel conditions and security requirements.

\begin{figure}
	\includegraphics[width=1.0\linewidth]{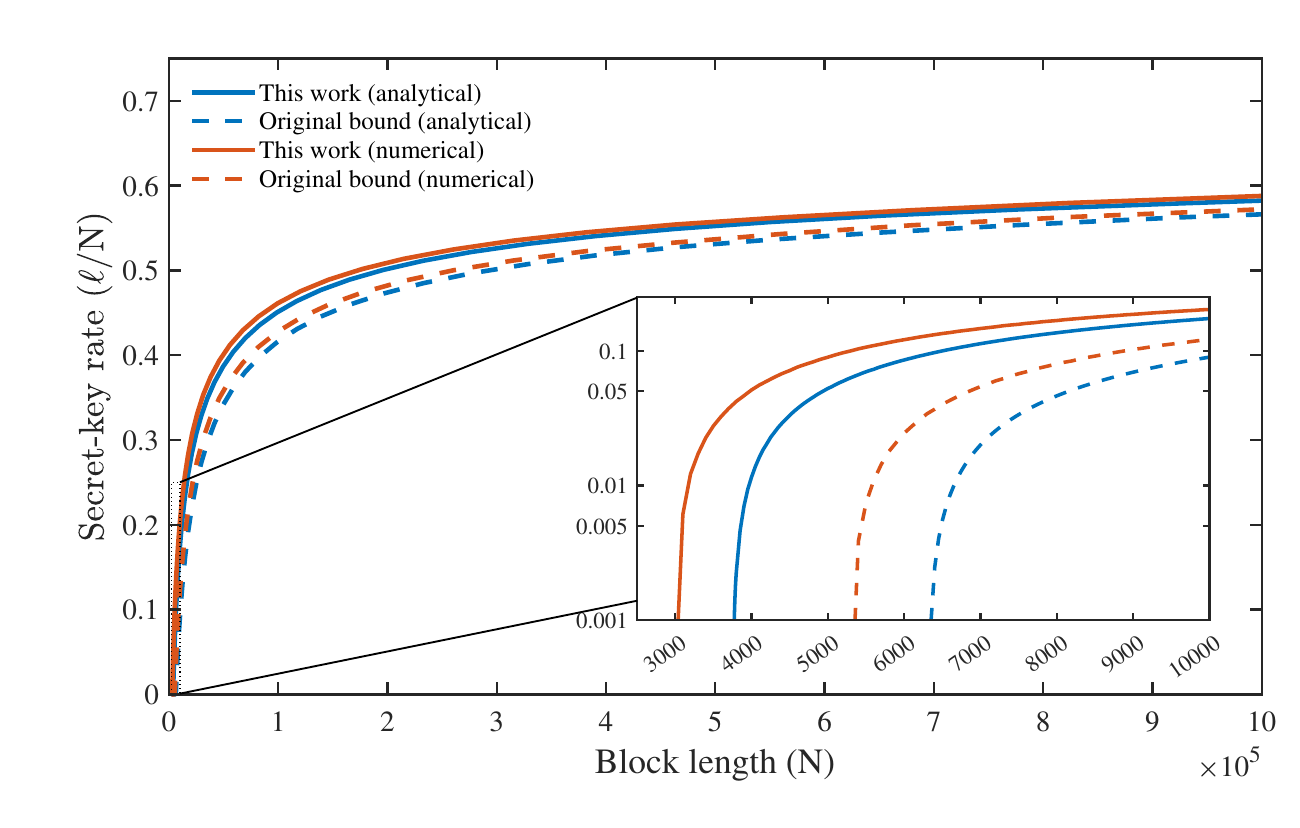}
        \caption{Secret-key rate $R=\ell/N$ versus sifted block size $N$ for three-intensity decoy-state BB84 at a total system loss of $\lambda=30~\mathrm{dB}$. The blue and orange dashed curves are calculated using the phase-error bounds originally published in Eqs.~(20) and (35), respectively, of the Supplemental Material of Ref.~\cite{mannalath2025sharp, mannalath_correction_note}. The corresponding solid curves use the joint phase-error estimation developed in this work with the same analytical and numerical statistical tools, respectively. The inset shows the small-block regime near the onset of positive key generation. The parameters $\mu$, $\nu$, $p_\mu$, $p_\nu$, and $q_X$ are optimized separately for each of the four implementations at each block size. The remaining parameters are given in Table~\ref{tab:simulation_parameters}. }    

\label{fig:key_fraction}
\end{figure}

\subsection{Numerical results}

Figure~\ref{fig:key_fraction} compares the optimized secret-key rate obtained with conventional and joint phase-error estimation using analytical and numerical statistical tools. Blue and orange curves represent the analytical and numerical configurations, respectively, while dashed and solid curves correspond to the conventional and joint estimates. The inset highlights the onset of positive key generation in the small-block regime.

For the analytical implementation, the first positive key on the sampled block-size grid is obtained at $N=6350$ with the conventional estimate and at $N=3760$ with the joint estimate, corresponding to a reduction of approximately $40\%$. In addition to lowering this data requirement, the joint estimate increases the extractable key length at a fixed sifted block size. At $N=10^4$, the optimized secret-key rate rises from approximately $0.0897$ to $0.174$, corresponding to nearly twice as many secret-key bits for the same sifted block size. The numerical implementation likewise benefits from the joint treatment, yielding higher secret-key rate than the conventional numerical benchmark in the investigated positive-key regime. The improvement is particularly apparent for short blocks, showing that endpoint-wise substitutions can retain appreciable conservatism even when numerical statistical tools are used.

The joint analytical implementation also outperforms the conventional numerical implementation in the positive-key regime shown in Fig.~\ref{fig:key_fraction}. This comparison illustrates the benefit of retaining the common dependence on the single-photon counts, alongside improvements in the underlying statistical bounds.

\section{\label{sec:conclusion}Conclusion}

We have developed a joint finite-statistics approach to phase-error estimation in decoy-state BB84. The method maximizes the sharp random-sampling threshold over the integer-valued single-photon detection and error count configurations compatible with the decoy-state confidence bounds and deterministic count constraints. By using each admissible count configuration consistently, the approach avoids the additional relaxation introduced by separate worst-case endpoint substitutions. For identical statistical inputs, the resulting phase-error bound is no larger than the conventional estimate, while retaining the original parameter-estimation failure budget and composable-security guarantee.

Numerical simulations of three-intensity decoy-state BB84 at a total system loss of $30~\mathrm{dB}$, with independent parameter optimization for all four implementations, show improved finite-key performance with both analytical and numerical statistical tools. For the analytical implementation, the first positive-key block size on the sampled grid decreases from $6350$ to $3760$, corresponding to a reduction of approximately $40\%$. The numerical implementation also improves the achievable secret-key rate, with the benefit most apparent in the small-block regime.

The method is particularly relevant to free-space QKD with restricted data-acquisition windows, such as satellite-to-ground links and links involving moving aerial or ground terminals. In these settings, channel loss and intermittent connectivity can limit the sifted data available for key extraction. Reducing the finite-data requirement may therefore facilitate key generation during short communication sessions and improve the use of available transmission opportunities. Since the construction relies on existing decoy-state observations, it can be integrated into finite-key postprocessing while retaining the underlying protocol and security requirements. Further evaluation using measured time-dependent channel data would help quantify its practical benefits for satellite and mobile-platform QKD.

\begin{acknowledgments}
This work was supported by the National Natural Science Foundation of China (Grant No. 62425507, 62531023, 62271463, 62301524, 62371437) and Quantum Science and Technology-National Science and Technology Major Project 2026ZD0300102.
\end{acknowledgments}

\appendix

\section{\label{app:channel}Channel model}

Here, we describe the detector and channel model used in the decoy-state BB84 simulations presented in the main text.  For an emitted coherent state with intensity $k\in\mathcal K$, the expected detection rate and error rate are modeled as

\begin{equation}
 D_k=1-(1-2p_d)e^{-\eta k},
 \label{eq:channel_detection_gain}
\end{equation}
and
\begin{equation}
 T_k=p_d+e_{\rm mis}\bigl(1-e^{-\eta k}\bigr),
 \label{eq:channel_error_gain}
\end{equation}
respectively.  Here, $p_d$ is the dark-count rate, $e_{\rm mis}$ is the optical misalignment error, and $\eta=10^{-\lambda/10}$ is the overall transmittance for a total loss $\lambda$.

For a sifted block of size $N=N_Z+N_X$, the key- and test-basis block sizes are

\begin{equation}
 N_b=N\frac{q_b^2}{q_Z^2+q_X^2},
 \qquad b\in\{Z,X\}.
 \label{eq:channel_basis_blocks}
\end{equation}

Because $N_b$ counts detected events, the fraction associated with intensity $k$ is $p_kD_k/\sum_{k\in\mathcal K}p_kD_k$.  The mean detection and test-error counts used in the finite-key calculation are therefore

\begin{equation}
 \begin{split}
  \mathbb E[n_{b,k}]&=N_b\frac{p_kD_k}{\sum_{k\in\mathcal K}p_kD_k},
  \qquad b\in\{Z,X\},\\
  \mathbb E[m_{X,k}]&=N_X\frac{p_kT_k}{\sum_{k\in\mathcal K}p_kD_k}.
 \end{split}
 \label{eq:channel_expected_counts}
\end{equation}
The overall QBER and mean number of test-basis errors are

\begin{equation}
 \theta=\frac{\sum_{k\in\mathcal K}p_kT_k}{\sum_{k\in\mathcal K}p_kD_k},
 \qquad
 \mathbb E[M_X]=N_X\theta.
 \label{eq:channel_expected_qber}
\end{equation}
And the error-correction leakage is

\begin{equation}
 \lambda_{\rm EC}=f_{\rm EC}N_Zh_2(\theta).
 \label{eq:channel_ec_leakage}
\end{equation}

\section{\label{app:decoy}Decoy-state estimation with finite data}

\subsection{Confidence bounds on detection and error counts}

We use the standard three-intensity decoy-state analysis for phase-randomized coherent states \cite{lim2014concise,mannalath2025sharp}.  For an observed count $y$ among $n$ Bernoulli trials, let $B^-(\epsilon,y,n)$ and $B^+(\epsilon,y,n)$ denote lower and upper confidence bounds on the corresponding expected count.  Using the analytical confidence functions defined in Appendix~\ref{app:statistics}, we set

\begin{equation}
 B^\pm(\epsilon,y,n)
 =n\Gamma^\pm_{n,\epsilon}(y/n).
 \label{eq:Bpm_definition}
\end{equation}

The $N_b$ detections in basis $b$ are grouped according to the source intensity, with $n_{b,k}$ detections associated with intensity $k$.  Their confidence bounds are

\begin{equation}
 n_{b,k}^{\pm}
 =B^\pm(\epsilon,n_{b,k},N_b),
 \qquad b\in\{Z,X\},\quad k\in\mathcal K.
 \label{eq:intensity_detection_bounds}
\end{equation}
Similarly, let

\begin{equation}
 M_X=\sum_{k\in\mathcal K}m_{X,k}
\end{equation}
be the total number of observed errors in the test basis.  Among these $M_X$ error events, $m_{X,k}$ are associated with intensity $k$.  The corresponding confidence bounds are therefore

\begin{equation}
 m_{X,k}^{\pm}
 =B^\pm(\epsilon,m_{X,k},M_X),
 \qquad k\in\mathcal K.
 \label{eq:intensity_error_bounds}
\end{equation}
Each one-sided confidence bound fails with probability at most $\epsilon$.

\subsection{Bounds on single-photon counts}

Define the a priori probability that an emitted pulse contains one photon as

\begin{equation}
 \tau_1=\sum_{k\in\mathcal K}p_k e^{-k}k
 \label{eq:tau_one}
\end{equation}
and introduce

\begin{equation}
 d=\mu(\nu-\omega)-\nu^2+\omega^2.
 \label{eq:decoy_denominator}
\end{equation}
A lower bound on the number of single-photon events in basis $b\in\{Z,X\}$ is

\begin{equation}
 \begin{split}
 n_{1,b}^{L}={}&\frac{\tau_1\mu}{d}
 \left[
 \frac{e^\nu}{p_\nu}n_{b,\nu}^{-}
 -\frac{e^\omega}{p_\omega}n_{b,\omega}^{+}
 \right.\\[-1mm]
 &\left.\hspace{16mm}
 -\frac{\nu^2-\omega^2}{\mu^2}
 \frac{e^\mu}{p_\mu}n_{b,\mu}^{+}
 \right],
 \end{split}
 \label{eq:single_photon_lower}
\end{equation}
whereas an upper bound is

\begin{equation}
 n_{1,b}^{U}
 =\frac{\tau_1}{\nu-\omega}
 \left[
 \frac{e^\nu}{p_\nu}n_{b,\nu}^{+}
 -\frac{e^\omega}{p_\omega}n_{b,\omega}^{-}
 \right].
 \label{eq:single_photon_upper}
\end{equation}
Equation~\eqref{eq:single_photon_lower} uses three one-sided statistical bounds and therefore fails with probability at most $3\epsilon$. Equation~\eqref{eq:single_photon_upper} uses two and fails with probability at most $2\epsilon$.  


\subsection{Bounds on single-photon error count}

Applying the same decoy-state identities to the error events gives

\begin{equation}
 m_{1,X}^{U}
 =\frac{\tau_1}{\nu-\omega}
 \left[
 \frac{e^\nu}{p_\nu}m_{X,\nu}^{+}
 -\frac{e^\omega}{p_\omega}m_{X,\omega}^{-}
 \right]
 \label{eq:single_error_upper}
\end{equation}
and

\begin{equation}
 \begin{split}
 m_{1,X}^{L}={}&\frac{\tau_1\mu}{d}
 \left[
 \frac{e^\nu}{p_\nu}m_{X,\nu}^{-}
 -\frac{e^\omega}{p_\omega}m_{X,\omega}^{+}
  \right.\\[-1mm]
 &\left.\hspace{16mm}
 -\frac{\nu^2-\omega^2}{\mu^2}
 \frac{e^\mu}{p_\mu}m_{X,\mu}^{+}
 \right].
 \end{split}
 \label{eq:single_error_lower}
\end{equation}
The upper and lower error-count bounds fail with probabilities at most $2\epsilon$ and $3\epsilon$, respectively.  We further impose

\begin{equation}
 \begin{split}
  m_{1,X}^{L}&\leftarrow\max\{0,m_{1,X}^{L}\},\\
  m_{1,X}^{U}&\leftarrow
  \min\{M_X,n_{1,X}^{U},m_{1,X}^{U}\}.
 \end{split}
 \label{eq:error_count_clipping}
\end{equation}

The deterministic constraint $m_{1,X}\leq n_{1,X}$ is retained explicitly inside $\mathcal F$, rather than being relaxed to a relation between marginal endpoints.  Combining Eqs.~\eqref{eq:single_photon_lower}, \eqref{eq:single_photon_upper}, \eqref{eq:single_error_upper}, and \eqref{eq:single_error_lower} for both bases, Boole's inequality gives

\begin{equation}
 \Pr(\bar\Lambda)
 \leq(3+2+3+2+2+3)\epsilon
 =15\epsilon,
 \label{eq:decoy_union_budget}
\end{equation}
where

\begin{equation}
 \begin{split}
 \Lambda=\{&n_{1,Z}^{L}\leq n_{1,Z}\leq n_{1,Z}^{U},\ 
 n_{1,X}^{L}\leq n_{1,X}\leq n_{1,X}^{U},\\
 &m_{1,X}^{L}\leq m_{1,X}\leq m_{1,X}^{U}\}.
 \end{split}
 \label{eq:lambda_decoy_event}
\end{equation}

\section{\label{app:statistics}Finite-statistics bounds for phase-error estimation}

\subsection{Bernoulli confidence bounds}

Let $\hat p$ be the average of $n$ independent, not necessarily identically distributed Bernoulli random variables, and let $p=\mathbb E(\hat p)$.  For $\epsilon>0$, define

\begin{equation}
 \kappa_{n,\epsilon}=\frac{2}{9n}\ln\frac{1}{\epsilon}
 \label{eq:kappa_definition}
\end{equation}
and

\begin{equation}
 \gamma^{\pm}_{n,\epsilon}(x)
 =\frac{3\kappa_{n,\epsilon}+(1-2\kappa_{n,\epsilon})x
 \mathbin{\pm}3\sqrt{\kappa_{n,\epsilon}
 (\kappa_{n,\epsilon}+x-x^2)}}
 {1+4\kappa_{n,\epsilon}}.
 \label{eq:gamma_pm}
\end{equation}

We restrict the confidence limits to the physical interval $[0,1]$ by setting $\Gamma^-_{n,\epsilon}(x)=\max\{0,\gamma^-_{n,\epsilon}(x)\}$ and $\Gamma^+_{n,\epsilon}(x)=\min\{1,\gamma^+_{n,\epsilon}(x)\}$.  These functions satisfy the one-sided confidence guarantees \cite{mannalath2025sharp}

\begin{equation}
 \Pr[\Gamma^-_{n,\epsilon}(\hat p)>p]\leq\epsilon,
 \qquad
 \Pr[\Gamma^+_{n,\epsilon}(\hat p)<p]\leq\epsilon.
 \label{eq:Gamma_coverage}
\end{equation}

For an observed count $y=n\hat p$, multiplying these confidence limits by $n$ gives the bounds on the expected count $np$ used in
Eq.~\eqref{eq:Bpm_definition}.

\subsection{Random-sampling phase-error bound}

Using the single-photon quantities defined in Sec.~\ref{sec:protocol}, set

\begin{equation}
 \begin{aligned}
  N_1&=n_{1,Z}+n_{1,X},\\
  n&=n_{1,X},\\
  M&=m_{1,X},\\
  K&=m_{1,X}+m_{1,Z}^{\rm ph}.
 \end{aligned}
 \label{eq:sampling_count_correspondence}
\end{equation}
The test error rate and the phase-error rate of the key block are therefore

\begin{equation}
 \hat p=\frac{M}{n},
 \qquad
 \hat q=\frac{K-M}{N_1-n}=\phi_{1,Z}.
 \label{eq:sampling_rates}
\end{equation}

Because the basis choices are random, the $n$ test events form a uniformly selected subset of the $N_1$ single-photon events.  For fixed $N_1$, $n$, and $K$, the observed test error count $M$ therefore follows a hypergeometric distribution \cite{mannalath2025sharp}.  The total number of errors is divided between the test and key blocks, giving

\begin{equation}
 \frac{K}{N_1}
 =\frac{n\hat p+(N_1-n)\hat q}{N_1}.
 \label{eq:error_conservation}
\end{equation}
Applying the upper confidence function $\Gamma^+_{n,\epsilon}$ to the total error fraction $K/N_1$ gives the random-sampling guarantee

\begin{equation}
 \Pr\!\left[
 \hat q>q^{\rm th}_{N_1,n,\epsilon}(\hat p)
 \right]\leq\epsilon,
 \label{eq:random_sampling_statement}
\end{equation}
where

\begin{equation}
 q^{\rm th}_{N_1,n,\epsilon}(x)
 =\frac{N_1\Gamma^+_{n,\epsilon}(x)-nx}{N_1-n}.
 \label{eq:q_threshold_appendix}
\end{equation}

To make explicit how the test result and its finite-sampling uncertainty jointly determine the phase-error threshold, we have

\begin{equation}
 q^{\rm th}_{N_1,n,\epsilon}(x)
 =x+\frac{N_1}{N_1-n}
 \left[\Gamma^+_{n,\epsilon}(x)-x\right].
 \label{eq:q_threshold_decomposition_appendix}
\end{equation}
The first term is the observed test error rate, while the second transfers the finite-sampling uncertainty to the complementary key block.  Both terms depend on the same test-block size and error count.  In the notation of the main text,

\begin{equation}
 N_1=z+s,\qquad n=s,\qquad M=m,
\end{equation}
so Eq.~\eqref{eq:q_threshold_decomposition_appendix} gives Eq.~\eqref{eq:decomposed_threshold}.  The joint construction preserves this coupled dependence by evaluating the threshold with one count configuration at a time. When the single-photon counts are known only through decoy-state confidence intervals, the phase-error estimate must cover every configuration compatible with those intervals.

The analytical confidence function $\Gamma^+_{n,\epsilon}$ can also be replaced by the exact upper confidence limit $CP^+_{N,n,\epsilon}$ obtained by inverting the hypergeometric cumulative distribution \cite{mannalath2025sharp}.  The corresponding threshold is

\begin{equation}
 q^{{\rm th},C}_{N_1,n,\epsilon}(x)
 =\frac{
 N_1CP^+_{N_1,n,\epsilon}(x)-nx
 }{N_1-n}.
 \label{eq:exact_sampling_threshold}
\end{equation}
The joint construction applies in the same way because it requires only a valid random-sampling threshold for each allowed count configuration.






\section{One-dimensional evaluation of the analytical joint bound}
\label{app:reduction}

In this appendix, we reduce the analytical joint phase-error bound to a one-dimensional integer search. We consider the feasible set defined in Eq.~\eqref{eq:joint_feasible_set} and assume that it is nonempty, with $z,s\geq1$. The reduction uses monotonicity in the single-photon key-block count $z$
and concavity in the test error count $m$.

For fixed $(s,m)$, let $r=m/s$.
Equation~\eqref{eq:decomposed_threshold} gives
\begin{equation}
 q_{\epsilon}(z,s,m)
 =
 r+\left(1+\frac{s}{z}\right)
 \left[\Gamma^+_{s,\epsilon}(r)-r\right].
 \label{eq:reduction_threshold}
\end{equation}
Since $\Gamma^+_{s,\epsilon}(r)\geq r$ for $0\leq r\leq1$,
\begin{equation}
 \frac{\partial q_{\epsilon}(z,s,m)}{\partial z}
 =
 -\frac{s}{z^2}
 \left[\Gamma^+_{s,\epsilon}(r)-r\right]
 \leq0.
 \label{eq:reduction_z_monotonicity}
\end{equation}
Thus, the threshold is maximized at $z_0=\underline z$. For the feasible set considered here, the constraints on $z$ are independent of those on $(s,m)$, so this endpoint remains feasible for every admissible test configuration.

The constraint $m\leq s$ restricts the remaining integer ranges to
\begin{equation}
 \begin{aligned}
  s_0&=\max\{\underline s,\underline m\},\\
  a&=\underline m,\\
  b_s&=\min\{\overline m,s\}.
 \end{aligned}
 \label{eq:reduction_ranges}
\end{equation}
Accordingly, $s$ ranges from $s_0$ to $\overline s$, and the admissible error counts at each $s$ satisfy $a\leq m\leq b_s$.

To maximize over $m$ at fixed $s$, define
\begin{equation}
 g_s(m)
 =
 q_{\epsilon}(z_0,s,m)
 =
 \frac{(z_0+s)\Gamma^+_{s,\epsilon}(m/s)-m}{z_0}.
 \label{eq:reduction_error_profile}
\end{equation}
For $\kappa_{s,\epsilon}>0$, the analytical confidence function in Eq.~\eqref{eq:gamma_pm} satisfies
\begin{equation}
 \frac{d^2\gamma^+_{s,\epsilon}(r)}{dr^2}
 =
 -\frac{3\sqrt{\kappa_{s,\epsilon}}}
 {4(\kappa_{s,\epsilon}+r-r^2)^{3/2}}
 <0.
 \label{eq:reduction_gamma_concavity}
\end{equation}
Hence $\gamma^+_{s,\epsilon}$ is strictly concave. Clipping a concave function from above by a constant preserves concavity, so $\Gamma^+_{s,\epsilon}=\min\{1,\gamma^+_{s,\epsilon}\}$ is concave. Equation~\eqref{eq:reduction_error_profile} then shows that $g_s$ is concave on its feasible interval.

This concavity permits the integer maximizer to be located through adjacent differences:
\begin{equation}
 D_s(j)=g_s(j+1)-g_s(j),
 \qquad a\leq j<b_s.
 \label{eq:reduction_adjacent_difference}
\end{equation}
The sequence $D_s(j)$ is nonincreasing. If $a=b_s$, the unique admissible count is $m_\star(s)=a$. Otherwise, we take $m_\star(s)=a$ when $D_s(a)\leq0$. If this condition does not hold and $D_s(b_s-1)\geq0$, we take $m_\star(s)=b_s$. In the remaining case, $D_s(a)>0>D_s(b_s-1)$, and a binary search locates the
first integer $j$ satisfying $D_s(j)\leq0$. Taking $m_\star(s)=j$ gives a maximizer. If the difference at this sign change is zero, both $j$ and $j+1$ are maximizers.

Define the optimized test-block profile as
\begin{equation}
 G(s)=q_{\epsilon}(z_0,s,m_\star(s)).
 \label{eq:reduction_test_profile}
\end{equation}
The joint phase-error bound becomes
\begin{equation}
 \phi_{\rm joint}
 =
 \min\left\{1,
 \max_{\substack{s\in\mathbb Z\\
                 s_0\leq s\leq\overline s}}
 G(s)
 \right\}.
 \label{eq:joint_one_dimensional}
\end{equation}
This expression is exactly equal to the three-variable maximization in Eq.~\eqref{eq:joint_phase_bound}; the reduction introduces no additional relaxation.

The outer search includes every admissible integer value of $s$ and requires no monotonicity or unimodality assumption about $G(s)$. Let $L_s$ denote the number of admissible test-block counts and $L_m$ the largest number of admissible error counts at any fixed $s$. The complete evaluation then requires $O[L_s(1+\log L_m)]$ threshold evaluations.

A finite-precision implementation must preserve the upper-bound guarantee for the complete maximum. This requires controlling both function-evaluation errors and the sign comparisons used in the inner search. If the evaluation cannot be completed or certified, a valid conventional upper envelope can be used as a conservative fallback. A maximum over only a subset of the feasible configurations does not provide this guarantee.

\section{One-dimensional evaluation of the numerical joint bound}
\label{app:numerical}

In this appendix, we describe the evaluation of the numerical joint phase-error bound using hypergeometric Clopper--Pearson inversion~\cite{mannalath2025sharp}. 
For a population of $z+s$ single-photon events containing $K$ errors, define the hypergeometric cumulative probability
\begin{equation}
 H_{z,s}(K;m)
 =
 \sum_{j=0}^{m}
 \frac{\binom{K}{j}\binom{z+s-K}{s-j}}
      {\binom{z+s}{s}},
 \label{eq:numerical_hypergeometric_cdf}
\end{equation}
where binomial coefficients outside their admissible ranges are zero. The integer inversion is defined by
\begin{equation}
 \begin{aligned}
 K_{\epsilon}(z,s,m)
 =\min\Bigl\{
 &K\in\{0,\ldots,z+s\}:\\
 &\frac{K}{z+s}\geq\frac{m}{s},\
 H_{z,s}(K;m)\leq\epsilon
 \Bigr\}.
 \end{aligned}
 \label{eq:numerical_integer_inversion}
\end{equation}
If the defining set is empty, we set $K_{\epsilon}=z+s+1$. Since $H_{z,s}(K;m)$ is nonincreasing in $K$, the inversion can be performed by integer binary search. Equivalently,
$K_{\epsilon}(z,s,m)=(z+s)\mathcal{CP}^{+}_{z+s,s,\epsilon}(m/s)$,
and the corresponding phase-error threshold is
\begin{equation}
 \begin{aligned}
 q_{\epsilon}^{\rm num}(z,s,m)
 &=
 \frac{
 (z+s)\mathcal{CP}^{+}_{z+s,s,\epsilon}(m/s)-m
 }{z}\\
 &=
 \frac{K_{\epsilon}(z,s,m)-m}{z}.
 \end{aligned}
 \label{eq:numerical_threshold}
\end{equation}

The required monotonicities follow from sampling couplings. At fixed $(z,s)$, changing one error-free population event into an error increases the test error count by at most one. Hence,
\begin{equation}
H_{z,s}(K+1;m+1)\ge H_{z,s}(K;m),
\end{equation}
which, by Eq.~\eqref{eq:numerical_integer_inversion}, implies $K_\epsilon(z,s,m+1)\ge K_\epsilon(z,s,m)+1$. Thus, $q_\epsilon^{\mathrm{num}}$ is nondecreasing in $m$.

At fixed $(z,K)$, adding one error-free event while retaining a uniformly selected key block of size $z$ makes the key error count stochastically nonincreasing, and therefore the complementary test error count stochastically nondecreasing. Consequently,
\begin{equation}
H_{z,s+1}(K;m)\le H_{z,s}(K;m).
\end{equation}
Equation~\eqref{eq:numerical_integer_inversion} then gives $K_\epsilon(z,s+1,m)\le K_\epsilon(z,s,m)$, so $q_\epsilon^{\mathrm{num}}$ is nonincreasing in $s$. We therefore define

\begin{equation}
 s_0=\max\{\underline s,\underline m\},
 \qquad
 m_0=\min\{\overline m,s_0\}.
 \label{eq:numerical_reduced_counts}
\end{equation}
If $m_0=s_0$, the feasible set contains a test configuration consisting entirely of errors, and the joint bound is unity. Otherwise, $\overline m<s_0$, so the largest admissible error count is $m_0=\overline m$ for every feasible $s$. The two monotonicity properties then give
\begin{equation}
 \phi_{\rm joint}^{\rm num}
 =
 \min\left\{
 1,\
 \max_{\substack{z\in\mathbb Z\\
                 \underline z\leq z\leq\overline z}}
 \frac{K_{\epsilon}(z,s_0,m_0)-m_0}{z}
 \right\}.
 \label{eq:numerical_one_dimensional}
\end{equation}
For the feasible set considered here, this reduction is exactly equivalent to the three-variable maximization and introduces no additional relaxation.

At fixed $(s,m,K)$, adding an error-free population event makes the error count in a uniformly selected test sample of size $s$ stochastically nonincreasing. Thus, $H_{z+1,s}(K;m)\ge H_{z,s}(K;m)$, which implies that $K_\epsilon(z,s,m)$ is nondecreasing in $z$.
However, the ratio in Eq.~\eqref{eq:numerical_one_dimensional} need not be monotone. Evaluating only the two endpoints is therefore insufficient.
Suppose the numerical inversion provides
$K^-(z)\leq K_{\epsilon}(z,s_0,m_0)\leq K^+(z)$.
For an integer interval $[a,b]$ between evaluated points,

\begin{equation}
 \begin{aligned}
 &\min\{1,q_{\epsilon}^{\rm num}(z,s_0,m_0)\}
 \leq U(a,b),\\
 &U(a,b)
 :=
 \min\left\{1,\frac{K^+(b)-m_0}{a}\right\},
 \qquad a\leq z\leq b.
 \end{aligned}
 \label{eq:numerical_interval_envelope}
\end{equation}
Intervals containing no unevaluated integer require only their endpoint bounds.

The search evaluates both endpoints of the full integer range and covers all intervening integers with interval upper bounds. Unresolved intervals with the largest upper bounds are then bisected. Evaluated points provide a global lower bound $\Phi_L$, while all point and interval upper bounds provide a global upper bound $\Phi_U$. The latter can also be tightened using a valid conventional upper envelope. When $\Phi_U-\Phi_L$ reaches the prescribed tolerance or the computational budget is exhausted, the algorithm returns $\Phi_U$, rather than the maximum over evaluated points alone.

A finite-precision implementation must control errors in the hypergeometric inversion. Tail probabilities are evaluated in logarithmic form, with an upper bound retained for any unsummed remainder. An inversion bracket is narrowed only when the cumulative-probability enclosure lies entirely above $\epsilon$ or at or below $\epsilon$; otherwise, the corresponding integer uncertainty is retained. The upper-bound guarantee requires valid numerical enclosures. If these cannot be obtained, a valid conservative bound must be used as a fallback.

\bibliography{apssamp.bib}

\end{document}